\documentclass{article}
\usepackage{graphicx} 

\title{Combining Neural Networks and Physics-Based Analysis for Elemental Identification in X-Ray Fluorescence Spectra}
\author{Thomas Ammendola}
\date{December 2026}

\usepackage[hidelinks]{hyperref}
\usepackage{hyperref}
\usepackage{float}

\begin{document}

\maketitle
\begin{abstract}
Elemental identification in X-ray fluorescence (XRF) spectra can be challenging due to overlapping emission lines, weak signals and detector artefacts. This study presents a method combining synthetic spectrum generation, deep learning and physics-based spectral analysis.

A convolutional neural network (CNN), a Vision Transformer (ViT) and a hybrid CNN--ViT were trained on synthetic spectra covering 87 elements in the energy range of 1--16~keV. On a common synthetic benchmark, the three architectures achieved micro-$F_1$ scores of 0.870, 0.877 and 0.876, respectively.

The method was also evaluated on seven experimental steel reference samples. Peak and shoulder detection, combined with physical verification, provided additional information for identifying characteristic emission lines and spectral artefacts. Ambiguous interpretations were retained for user review.

A collective supervision method was developed to analyse campaigns of comparable spectra. On a separate synthetic test set, applying the proposed corrections increased the detectable micro-$F_1$ score of the ViT from 0.894 to 0.943, precision from 0.936 to 0.988 and recall from 0.856 to 0.902.

These results highlight the potential of combining neural networks with physical knowledge and information from multiple measurements. Further experimental validation is needed to assess the reliability of the method across different materials and measurement conditions.

\end{abstract}\clearpage

\section{Introduction}
X-ray fluorescence (XRF) spectroscopy is a widely used non-destructive technique for determining the elemental composition of materials. However, elemental identification can be challenging due to overlapping emission lines, weak signals and instrumental artefacts \cite{crawford2021}. For example, the As K$\alpha$ and Pb L$\alpha$ lines are separated by approximately 10~eV \cite{kunimura2016}, which is considerably smaller than the energy resolution of the detector used in this study.

Conventional XRF analysis relies on physical models and spectral fitting, as implemented in software such as PyMca \cite{sole2007}. Recent studies have also investigated deep learning for pigment classification \cite{jones2022,daimellah2026}, fluorescence line intensity estimation \cite{preisler2024} and elemental identification \cite{chang2024}. However, transferring models trained on synthetic spectra to experimental measurements remains challenging.

In this work, we investigate the combination of neural networks and physics-based spectral analysis for qualitative elemental identification. A synthetic spectrum generator was developed to train four classification models covering 87 elements, including logistic regression, a convolutional neural network (CNN), a Vision Transformer (ViT) and a hybrid CNN--ViT.

An independent spectral analysis is performed to detect peaks and shoulders, verify characteristic emission lines and identify instrumental artefacts. We also investigate whether information shared across comparable samples within a measurement campaign can improve elemental identification.

The proposed methodology is evaluated on synthetic spectra and examined using seven experimental steel reference samples.

\section{Materials and methods}
\begin{figure}[H]
    \centering
    \includegraphics[width=\textwidth]{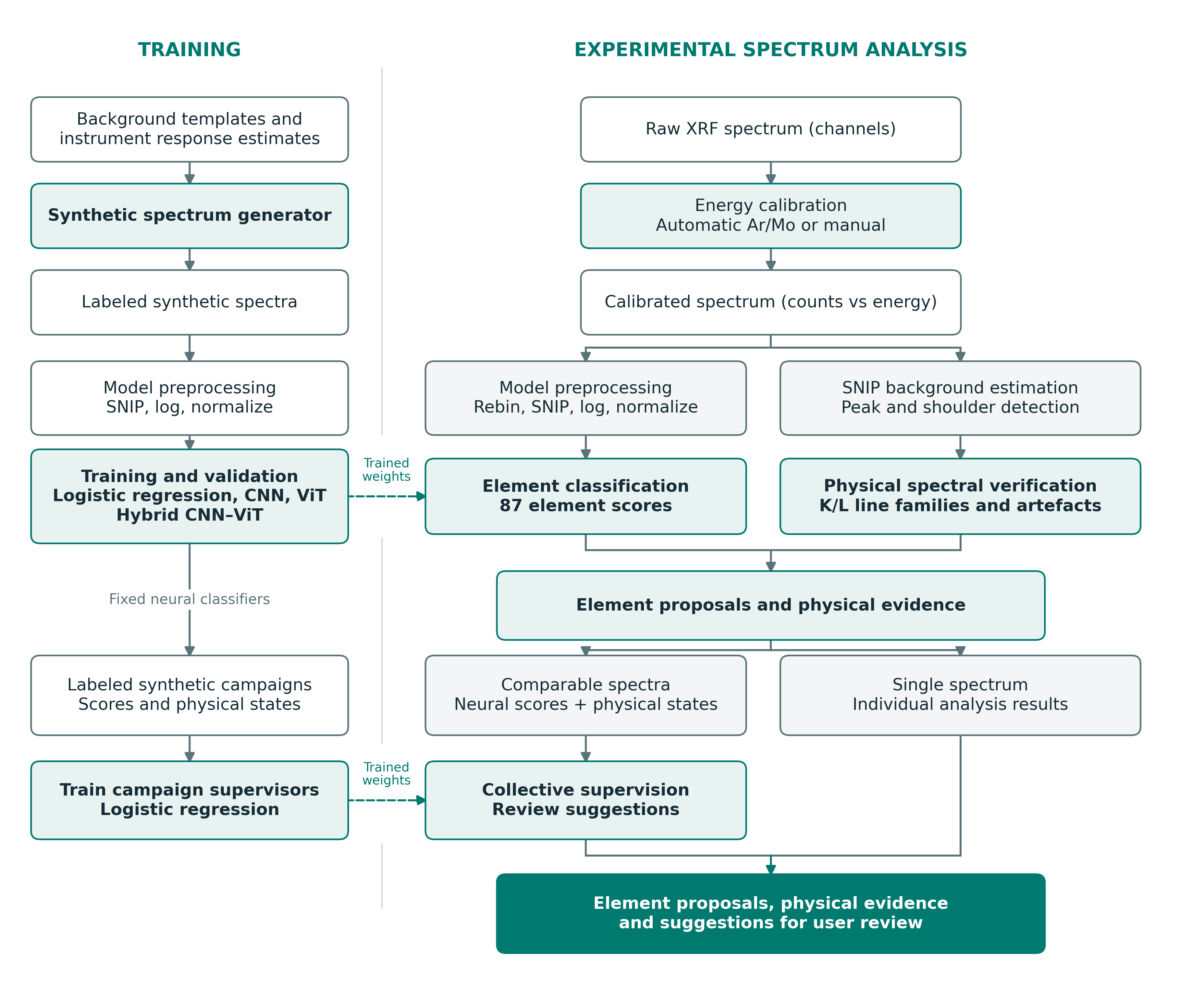}
    \caption{ Overview of the proposed methodology for XRF elemental identification.}
    \label{fig:architecture}
\end{figure}

The proposed methodology consists of two main stages, model training and experimental spectrum analysis, as illustrated in Figure~\ref{fig:architecture}.

The classification models are trained on synthetic XRF spectra. During experimental analysis, classification and physical verification are performed independently. Their results are then combined to identify elements and highlight ambiguous interpretations.

When comparable spectra are available, collective supervision can also be performed at the campaign level.

\subsection{Experimental setup}
The experimental XRF spectra were acquired in air using a molybdenum (Mo) anode X-ray tube operated at 50~kV and 1~mA. A silicon drift detector (SDD) coupled to a KETEK DPP2 digital pulse processor was used. The nominal energy resolution was approximately 129~eV full width at half maximum (FWHM) at the Mn K$\alpha$ line (5.9~keV).

Each spectrum was acquired over 900~s and recorded using 4096 channels. The full spectrum was retained for energy calibration, while the subsequent analysis was restricted to the energy range between 1 and 16~keV.

Seven steel reference samples (SS431--SS435 and SS451--SS452) were selected to investigate the behaviour of the classification models and the physics-based spectral analysis on experimental measurements.

These measurements were also used to characterise the instrument response and refine the synthetic spectrum generator, particularly the shape and width of the iron emission peaks. Additional experimental measurements were used to characterise background variations.

Since the reference samples contributed to the development of the methodology, they do not constitute an independent experimental validation dataset.

\subsection{Spectral preprocessing}
Spectral preprocessing aims to provide consistent inputs to the classification models while preserving the original measured counts for physics-based spectral analysis.

\subsubsection*{Energy calibration}
The detector channels are converted into energy using a linear calibration:

\begin{equation}
    E(c) = ac + b
    \label{eq:calibration}
\end{equation}

where $c$ is the channel number, $a$ is the energy gain in keV/channel and $b$ is the energy offset in keV.

Automatic calibration uses two reference peaks associated with argon fluorescence from the surrounding air and the molybdenum X-ray source. The reference energies are 2.95770~keV for Ar K$\alpha_1$ and 17.47934~keV for Mo K$\alpha_1$ \cite{xraydatabooklet}.

The Mo K$\beta$ peak provides an additional consistency check when detected. Manual calibration using two reference peaks is also available when automatic calibration is unsuccessful or ambiguous.

\subsubsection*{Spectral resampling}
For classification, the calibrated spectrum is resampled onto a uniform energy grid ranging from 1 to 16~keV, with a step of 0.01~keV. This produces an input vector containing 1501 values.

The measured counts are redistributed according to the overlap between the original and target energy bins. This procedure preserves the integrated counts over the selected energy range and ensures that all classification models receive spectra with the same energy sampling.

\subsubsection*{Background subtraction}
The spectral background is estimated using the Statistics-sensitive Non-linear Iterative Peak-clipping (SNIP) algorithm \cite{ryan1988}, implemented in the \texttt{pybaselines} library \cite{pybaselines}.

Background estimation is restricted to the selected energy range. A maximum half-window of 0.25~keV is used, corresponding to 25 energy bins for the classification input.

The background-corrected spectrum is calculated as:

\begin{equation}
    r_i = N_i - B_i
    \label{eq:background_subtraction}
\end{equation}

where $N_i$ represents the measured counts and $B_i$ is the estimated background in energy bin $i$. Negative residuals are preserved.

\subsubsection*{Logarithmic transformation and normalisation}
XRF spectra can contain elemental contributions with intensities differing by several orders of magnitude. To reduce the influence of dominant peaks while retaining weaker contributions, a signed logarithmic transformation is applied:

\begin{equation}
    z_i = \mathrm{sgn}(r_i)\ln(1 + |r_i|)
    \label{eq:signed_log}
\end{equation}

Each spectrum is then normalised by its maximum absolute value:

\begin{equation}
    x_i = \frac{z_i}{\max_j |z_j|}
    \label{eq:normalisation}
\end{equation}

The resulting input values lie within the interval $[-1,1]$. The same background subtraction, logarithmic transformation and normalisation are applied to synthetic and experimental spectra before classification.

\subsubsection*{Preprocessing for physical analysis}
Peak and shoulder detection is performed separately on the background-corrected spectrum using the original calibrated energy grid. The original measured counts are retained for physical spectral fitting.

\subsection{Synthetic spectrum generation}
\label{sec:synthetic_generation}

Due to the limited availability of annotated experimental spectra,
a synthetic spectrum generator was developed to train and evaluate the classification models.

\subsubsection*{Elemental contributions}
A catalogue of K and L emission lines covering 87 elements was constructed using the \texttt{xraylib} library \cite{xraylib2011}.

An approximate excitation spectrum was defined for the molybdenum tube operating at 50~kV. It combines a continuous bremsstrahlung spectrum with the characteristic K emission lines of molybdenum. Relative line intensities were calculated using fluorescence production cross-sections and radiative transition rates.

Elemental intensities were randomly sampled over several orders of magnitude to generate individual elements, mixtures and spectra containing a dominant element with minor contributions. Particular attention was given to Fe-dominated spectra to reproduce the conditions observed in the steel reference samples.

Argon fluorescence was systematically included to account for measurements performed in air.

\subsubsection*{Detector response and instrumental artefacts}
Emission lines were represented by Gaussian profiles with an energy-dependent width. The simulated energy resolution at 5.9~keV was varied between 120 and 160~eV.

Additional variations were introduced in the relative intensities and positions of the emission lines. Broader components and asymmetric tails were added to the Fe emission lines to better reproduce the experimental peak shapes.

Silicon escape peaks were simulated approximately 1.74~keV below their parent emission lines. Pile-up contributions were generated using the self-convolution of the simulated signal, allowing photon pairs from the same or different elements to be considered.

\subsubsection*{Background and counting statistics}
Background profiles were extracted from experimental measurements using the SNIP algorithm \cite{ryan1988}. A total of 64 background templates were retained, with 36 used for training and 28 for validation. Their intensities and shapes were randomly modified during spectrum generation.

Counting noise was introduced using Poisson statistics:

\begin{equation}
    N_i \sim \mathrm{Poisson}(S_i + B_i)
\end{equation}

where $S_i$ is the expected signal, including instrumental artefacts, and $B_i$ is the background in energy bin $i$.

An additional noise model was used for half of the simulated spectra to approximate the effects of count redistribution during spectral resampling.

\subsubsection*{Elemental detectability}
Each synthetic spectrum is associated with a binary label vector indicating the elements included in the simulation.

Since some elemental contributions may be too weak to be detected, a signal-to-noise statistic was calculated for each element:

\begin{equation}
    \mathrm{SNR}_e^2 =
    \sum_i \frac{S_{e,i}^2}{\max(S_i+B_i,1)}
\end{equation}

where $S_{e,i}$ represents the expected contribution of element $e$ in energy bin $i$.

Positive labels with $\mathrm{SNR}_e < 5$ were excluded from the neural network training loss. This empirical criterion does not represent an experimental detection limit.

The generator was designed for qualitative elemental identification. Simulated intensities represent expected counts rather than elemental concentrations. Matrix effects and detector efficiency are only partially represented.

\subsection{Element classification models}
\label{sec:classification_models}

Elemental identification is treated as a multi-label classification problem, since several elements can be present in the same spectrum. Each model receives a preprocessed spectrum containing 1501 energy bins and produces 87 element scores.

A sigmoid function is applied to each output:

\begin{equation}
    p_e = \frac{1}{1+\exp(-z_e)}
    \label{eq:sigmoid}
\end{equation}

where $z_e$ is the model output for element $e$. An element is proposed when its score reaches a threshold selected during validation.

\subsubsection*{Logistic regression}
Logistic regression was used as a baseline to evaluate the benefit of more complex architectures. An independent binary classifier was trained for each element.

For an input spectrum $\mathbf{x}$, the corresponding output is calculated as:

\begin{equation}
    z_e = \mathbf{w}_e^{T}\mathbf{x} + b_e
    \label{eq:logistic}
\end{equation}

where $\mathbf{w}_e$ and $b_e$ are the learned coefficients and intercept, respectively.

\subsubsection*{Convolutional neural network}
Convolutional neural networks (CNNs) extract local features using trainable filters \cite{lecun1998}. In XRF spectra, these features may correspond to peak shapes, widths and
local variations in intensity.

The proposed one-dimensional CNN consists of two convolutional blocks. The first contains 12 filters of size 9 and the second contains 24 filters of size 7. Each convolution is followed by a ReLU activation function and max pooling.

The resulting feature maps are flattened into a vector of 9000 values and passed to a fully connected layer with 87 outputs.

\subsubsection*{Vision Transformer}
A one-dimensional adaptation of the Vision Transformer (ViT) \cite{dosovitskiy2021} was developed to examine relationships between different energy regions.

The input spectrum is divided into 100 overlapping patches of 20 energy bins, with a stride of 15 bins. Each patch is projected into a 48-dimensional representation. A learned positional embedding preserves information about its energy position.

The representations are processed by two Transformer encoder blocks, each containing four attention heads. The self-attention mechanism \cite{vaswani2017} allows the model to relate distant spectral regions, which may help identify characteristic emission lines belonging to the same element.

The resulting representations are flattened and passed to a fully connected layer with 87 outputs.

\subsubsection*{Hybrid CNN--ViT}
A hybrid architecture was developed to combine local feature extraction with the ability of the Transformer to examine relationships between distant spectral regions.

The convolutional blocks produce 24 feature maps containing 375 values each. Four consecutive positions are grouped across all feature maps to form 94 tokens, including one additional position introduced through zero padding.

Each token is projected into a 48-dimensional representation and processed by two Transformer encoder blocks with four attention heads. A fully connected layer produces the final 87 element scores.

The convolutional and Transformer components are trained jointly.

The main architectural characteristics and number of trainable
parameters of each model are summarised in
Table~\ref{tab:model_parameters}.

\begin{table}[htbp]
    \centering
    \small
    \setlength{\tabcolsep}{4pt}
    \renewcommand{\arraystretch}{1.2}
    \caption{Comparison of the four classification models.
    Features correspond to the number of input values supplied
    to the final classification layer.}
    \label{tab:model_parameters}

    \begin{tabular}{lccrr}
        \hline
        Model &
        \shortstack{Convolutional\\blocks} &
        \shortstack{Transformer\\blocks} &
        Features &
        Parameters \\
        \hline
        Logistic regression & --- & --- & 1501 & 130,674 \\
        CNN                 & 2   & --- & 9000 & 785,247 \\
        ViT                 & --- & 2   & 4800 & 461,511 \\
        CNN--ViT            & 2   & 2   & 4512 & 441,975 \\
        \hline
    \end{tabular}
\end{table}

\subsection{Training and evaluation protocol}
\label{sec:training}
Logistic regression was trained using stochastic gradient descent on a fixed dataset of 6556 synthetic spectra over 120 epochs. A separate dataset of 1356 spectra was used for validation.

The neural networks were trained using the AdamW optimiser \cite{loshchilov2019} and a weighted binary cross-entropy loss to account for class imbalance. Weak elemental contributions were excluded from the loss calculation according to the detectability criterion described in Section~\ref{sec:synthetic_generation}.

The training dataset contained 10000 synthetic spectra and was regenerated every five epochs to increase sample diversity. A fixed validation dataset of 3000 spectra was used to monitor training.

The ViT and hybrid CNN--ViT were trained from random initialisation using a batch size of 64, an initial learning rate of $10^{-3}$ and a maximum of 40 epochs. The CNN was initialised using previously trained weights.

The model checkpoint with the highest validation macro F1 score was retained. Classification thresholds were selected using validation data.

\subsubsection*{Performance evaluation}
All four classifiers were evaluated on a common dataset of 1500 synthetic spectra generated using new elemental mixtures and counting noise. The background templates were shared with the validation dataset.

Classification performance was evaluated using precision, recall and the F1 score:

\begin{equation}
    F_1 = 2 \frac{\mathrm{Precision} \times \mathrm{Recall}}
    {\mathrm{Precision} + \mathrm{Recall}}
    \label{eq:f1_score}
\end{equation}

The micro F1 score aggregates predictions across all elements, while the macro F1 score gives equal importance to each element.

Additional metrics were calculated by excluding positive labels associated with elemental contributions below the simulated detectability threshold.

Since the models were trained under different initial conditions and using different datasets, the comparison reflects the performance of the trained models rather than the isolated effect of their architectures.

\subsection{Peak and shoulder detection}
\label{sec:peak_detection}
Peak and shoulder detection is performed independently of the classification models. This allows spectral features to be examined even when the corresponding elements have not been proposed by the classifier.

\subsubsection*{Peak detection}
A Gaussian smoothing filter with a standard deviation of 20~eV is applied to the background-corrected spectrum to reduce statistical fluctuations.

Local maxima are identified using the \texttt{SciPy} library \cite{virtanen2020}. Each candidate is evaluated according to its height, prominence and estimated local noise.

A peak is retained when its height and prominence reach at least five and three times the estimated noise, respectively. A minimum separation of 70~eV is imposed between detected
maxima.

Peak positions are then refined using parabolic interpolation between neighbouring channels.

\subsubsection*{Shoulder detection}
Overlapping emission lines may produce shoulders on the sides of stronger peaks without forming distinct local maxima.

To detect these features, the curvature of the spectrum is analysed at six Gaussian scales ranging from 20 to 50~eV. A shoulder candidate must be detected at a minimum of three different scales.

The corresponding spectral region is then fitted using one and two Gaussian components. The improvement obtained by adding a second component is evaluated using the Bayesian information criterion (BIC) \cite{schwarz1978}:

\begin{equation}
    \Delta\mathrm{BIC} = D_1 - D_2 - 3\ln(n)
    \label{eq:shoulder_bic}
\end{equation}

where $D_1$ and $D_2$ are the Poisson deviances of the two models and $n$ is the number of measured channels in the fitting region. The second Gaussian introduces three additional parameters corresponding to its area, position and width.

A shoulder is retained when $\Delta\mathrm{BIC}>0$ for both linear and quadratic local background models. The fitted positions must agree within 40~eV, and the fitted peak
positions and widths must remain away from their imposed bounds.

Detected shoulders are considered potential spectral contributions. Their elemental origin cannot be established from their shape alone.

\subsection{Physics-based spectral verification}
\label{sec:physical_verification}

Physical verification is performed independently of the classification scores. Its objective is to determine whether the detected peaks are consistent with characteristic emission lines or instrumental artefacts.

\subsubsection*{Spectral fitting}
The energy of each detected peak is compared with the theoretical K and L emission lines using a tolerance of $\pm 110$~eV to account for detector resolution and calibration uncertainties.

Candidate contributions are fitted locally using the original measured counts. The expected number of counts in each channel is expressed as:

\begin{equation}
    \lambda_i = B_i + \sum_{j=1}^{m} A_j G_{ij}
    \label{eq:physical_model}
\end{equation}

where $B_i$ is the local background, $A_j$ is the area of contribution $j$, and $G_{ij}$ represents its normalised spectral profile.

The emission lines are represented by Gaussian profiles with adjustable widths and energy shifts. The fitting procedure minimises the Poisson deviance \cite{baker1984}:

\begin{equation}
    D = 2 \sum_i
    \left[
    \lambda_i - N_i +
    N_i \ln\left(\frac{N_i}{\lambda_i}\right)
    \right]
    \label{eq:poisson_deviance}
\end{equation}

where $N_i$ represents the measured counts.

Each fit is compared with a reference fit excluding the proposed contribution. A minimum reduction in deviance of 15 is required, together with additional checks on the residuals and fitted parameters.

\subsubsection*{Emission line verification}
An energy match alone is insufficient to identify an element. Other characteristic emission lines are therefore examined to verify the consistency of their positions and relative intensities.

When two elemental contributions overlap, a joint fit is compared with the individual fits. Both contributions must also be supported by other characteristic emission lines.

The absence of a secondary emission line does not automatically exclude an element, since the line may be too weak or outside the selected energy range.

\subsubsection*{Instrumental artefact verification}
Detected peaks are also examined as possible silicon escape or pile-up peaks. Their expected energies are calculated from the measured positions of intense parent peaks.

The fitted widths and intensities are compared with those of the parent peaks to assess whether the proposed artefact is physically consistent.

When several interpretations remain possible, the corresponding peak is considered ambiguous. Shoulder candidates are also retained for further review, since their fitted profiles alone cannot establish their elemental origin.

\subsection{Element identification}
\label{sec:element_identification}
The final identification step combines the classification results with the physical verification of the detected spectral features.

Elements with classification scores at or above the selected threshold are proposed as candidates. Physical verification is performed independently, allowing additional elements to be considered even when their classification scores are below the threshold.

When a single interpretation is supported by the physical analysis, the corresponding peak is assigned automatically. This may include an elemental emission line, an overlap between two elements or an instrumental artefact.

Peaks with multiple possible interpretations, unidentified peaks and shoulder candidates are flagged for user review. The user can select one or several proposed contributions, provide an alternative interpretation or leave the feature unassigned.

Classification scores and physical fit quality are kept separate throughout the analysis. Neither represents a calibrated probability of elemental presence.

\subsection{Campaign-level supervision}
\label{sec:campaign_supervision}
Samples analysed during the same measurement campaign may belong to the same material family and share similar elemental compositions. Comparing their spectra can provide additional information to identify potential false positives and missed elements.

A collective supervisor was developed to examine the results obtained from each spectrum in the context of the other measurements.

\subsubsection*{Input features}
For each element, the supervisor uses the classification score and the result of the physical verification, represented by five possible states.

Three additional features are extracted from the other spectra in the campaign:

\begin{itemize}
    \item The fraction of spectra in which the element
    is proposed by the classifier.
    \item The median classification score of the element.
    \item The fraction of spectra providing supporting
    physical evidence.
\end{itemize}

The spectrum being evaluated is excluded from the calculation of these three features.

Two logistic regression models were compared. The local supervisor uses only information from the individual spectrum, while the collective supervisor includes the three additional
campaign features. The two models therefore use six and nine input features, respectively.

\subsubsection*{Training and evaluation}
A dataset of 200 synthetic campaigns was generated using the spectrum generator described in Section~\ref{sec:synthetic_generation}. Each campaign contains
between two and eight spectra with related but non-identical elemental compositions.

The dataset was divided into 120 training, 40 validation and 40 test campaigns. Entire campaigns were assigned to separate datasets to prevent information leakage.

Separate supervisors were trained for the CNN, ViT and hybrid CNN--ViT, while keeping the neural network weights fixed.

\subsubsection*{Identification review}
Two decision thresholds were selected using the validation campaigns to identify potential false positives and missed elements.

Physical evidence is also considered when generating these suggestions. An element supported by the physical analysis is retained even if it is uncommon within the campaign.

The original classification scores remain unchanged. Potential corrections are presented to the user for review.

\section{Results}
\subsection{Synthetic spectrum evaluation}
\label{sec:synthetic_evaluation}

\begin{figure}[H]
    \centering
    \includegraphics[width=\textwidth]{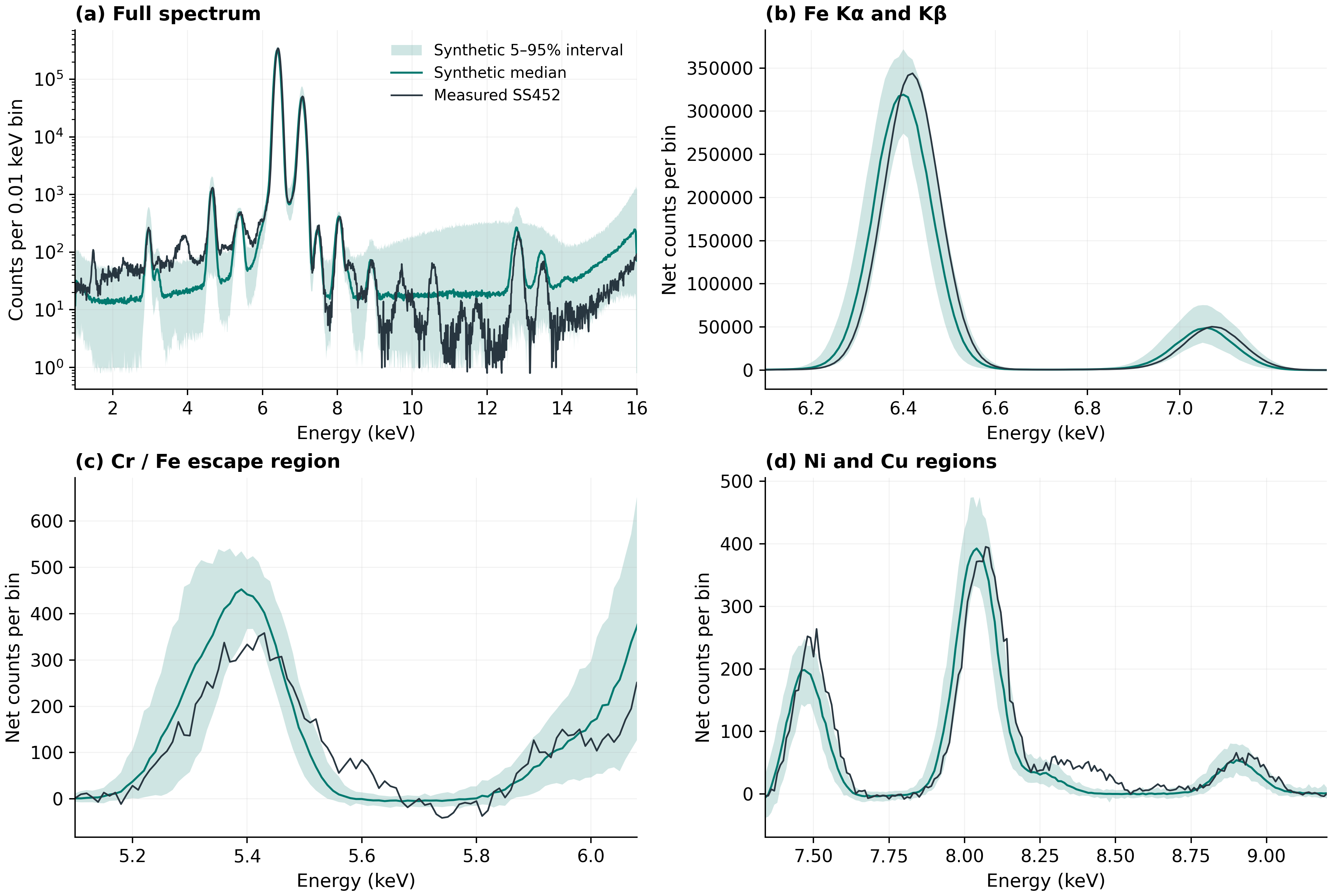}
    \caption{Comparison between the experimental SS452 spectrum
    and 100 synthetic spectra. (a) Full spectrum.
    (b) Fe K$\alpha$ and K$\beta$ peaks.
    (c) Cr and Fe escape region.
    (d) Ni and Cu regions.
    Background subtraction was applied in (b)--(d).
    The shaded areas represent the 5th to 95th percentiles
    of the simulated counts.}
    \label{fig:synthetic_evaluation}
\end{figure}

Figure~\ref{fig:synthetic_evaluation} compares the experimental spectrum of the SS452 reference sample with 100 synthetic spectra generated using a fixed combination of Fe, Cr, Ni and Cu.

The generator reproduces the dominant Fe emission lines, the main Ni and Cu peaks and the Fe pile-up peaks. Differences remain in the background, peak positions and overlapping spectral regions, particularly around 5.4~keV.

The Fe emission lines were examined using Gaussian fits with a local linear background. Table~\ref{tab:fe_comparison} compares the median peak widths and area ratios obtained
from the seven experimental reference samples and the 100 synthetic spectra.

\begin{table}[H]
    \centering
    \caption{Median Fe peak characteristics obtained from
    experimental and synthetic spectra.}
    \label{tab:fe_comparison}
    \begin{tabular}{lcc}
        \hline
        Parameter & Experimental & Synthetic \\
        \hline
        Fe K$\alpha$ FWHM (eV) & 142.3 & 143.9 \\
        Fe K$\beta$ FWHM (eV) & 149.6 & 149.3 \\
        K$\beta$/K$\alpha$ area ratio & 0.151 & 0.154 \\
        \hline
    \end{tabular}
\end{table}

The median peak widths and area ratios show close agreement between experimental and synthetic spectra. However, the reference samples contributed to the development of the
generator. This comparison therefore provides a consistency check and does not establish the accuracy of the simulation for all 87 elements.

\subsection{Classification performance}
\label{sec:classification_performance}

\begin{figure}[H]
    \centering
    \includegraphics[width=\textwidth]{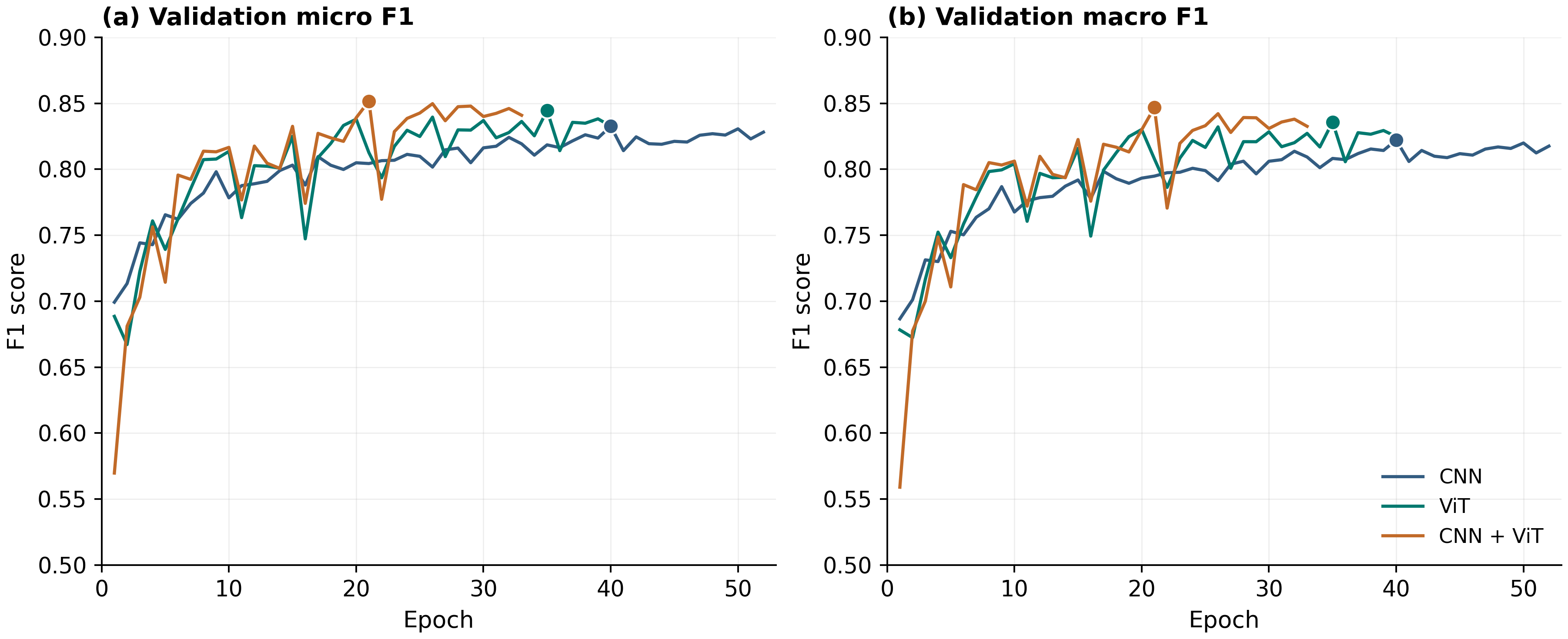}
    \caption{Validation micro and macro F1 scores during
    training using a classification threshold of 0.5.
    The markers indicate the selected checkpoints.}
    \label{fig:learning_curves}
\end{figure}

Figure~\ref{fig:learning_curves} shows the evolution of the validation micro and macro F1 scores during training for the three neural networks.

The best validation macro F1 scores were obtained at epochs 40, 35 and 21 for the CNN, ViT and hybrid CNN--ViT, respectively.

Table~\ref{tab:classification_performance} presents the results obtained on the common dataset of 1500 synthetic spectra using the classification threshold selected for each model.

\begin{table}[H]
    \centering
    \small
    \setlength{\tabcolsep}{3pt}
    \renewcommand{\arraystretch}{1.2}
    \caption{Classification performance on synthetic spectra.
    The subscript $d$ indicates metrics calculated using the
    detectability criterion. $P$ and $R$ denote precision
    and recall, respectively.}
    \label{tab:classification_performance}
    \begin{tabular}{lcccccc}
        \hline
        Model & Threshold & Micro $F_1$ & Macro $F_1$
        & $F_{1,d}$ & $P_d$ & $R_d$ \\
        \hline
        Logistic regression & 0.90 & 0.693 & 0.675
        & 0.709 & 0.797 & 0.639 \\
        CNN & 0.80 & 0.870 & 0.859
        & 0.890 & 0.956 & 0.833 \\
        ViT & 0.90 & \textbf{0.877} & \textbf{0.867}
        & \textbf{0.897} & 0.954 & \textbf{0.847} \\
        CNN--ViT & 0.80 & 0.876 & 0.865
        & 0.896 & \textbf{0.959} & 0.840 \\
        \hline
    \end{tabular}
\end{table}

All three neural networks outperformed logistic regression. The ViT achieved the highest micro and macro $F_1$ scores, although its micro-$F_1$ score exceeded that of the hybrid CNN--ViT by only 0.001.

For detectable elemental contributions, the hybrid CNN--ViT achieved the highest precision, while the ViT achieved the highest recall.

\subsection{Experimental spectra}
\label{sec:experimental_spectra}

The four classification models were evaluated on seven experimental steel reference samples using the same classification thresholds as in the synthetic evaluation.

For each sample, the proposed elements were compared with the available reference composition. Each reference contained 12 elements within the model catalogue, including Fe. Carbon was excluded from the comparison.

\begin{table}[H]
    \centering
    \small
    \renewcommand{\arraystretch}{1.2}
    \caption{Number of reference-listed elements identified
    by each classification model. Unlisted proposals correspond
    to elements absent from the available reference lists.}
    \label{tab:experimental_results}
    \begin{tabular}{lcccc}
        \hline
        Sample & Logistic & CNN & ViT & CNN--ViT \\
        \hline
        SS431 & 2 & 3 & 6 & 6 \\
        SS432 & 1 & 5 & 7 & 6 \\
        SS433 & 2 & 5 & 7 & 6 \\
        SS434 & 2 & 4 & 7 & 6 \\
        SS435 & 1 & 4 & 7 & 7 \\
        SS451 & 1 & 7 & 8 & 6 \\
        SS452 & 1 & 5 & 8 & 7 \\
        \hline
        Total (out of 84) & 10 & 33 & \textbf{50} & 44 \\
        Unlisted proposals & 2 & 23 & 22 & 16 \\
        \hline
    \end{tabular}
\end{table}

As shown in Table~\ref{tab:experimental_results}, logistic regression mainly identified the dominant element, Fe. The neural networks identified a larger number of minor elemental contributions.

The ViT identified 50 of the 84 reference-listed elemental occurrences, followed by the hybrid CNN--ViT with 44 and the CNN with 33. Among the neural networks, the hybrid model produced the fewest unlisted proposals.

For SS452, the ViT identified Si, Cr and Mo in addition to the reference-listed elements identified by the CNN. However, several expected elements remained undetected.

The results highlight differences between synthetic and experimental spectra. Some reference-listed elements may produce signals below the detection limit, while unlisted proposals may correspond to genuine elemental contributions or spectral artefacts.

Experimental F1 scores were therefore not calculated, since complete reference compositions and reliable detectability information were unavailable. Furthermore, these samples contributed to the development of the synthetic generator and do not constitute an independent validation dataset.

\subsection{Complete identification workflow}
\label{sec:complete_workflow}

\begin{figure}[H]
    \centering
    \includegraphics[width=\textwidth]{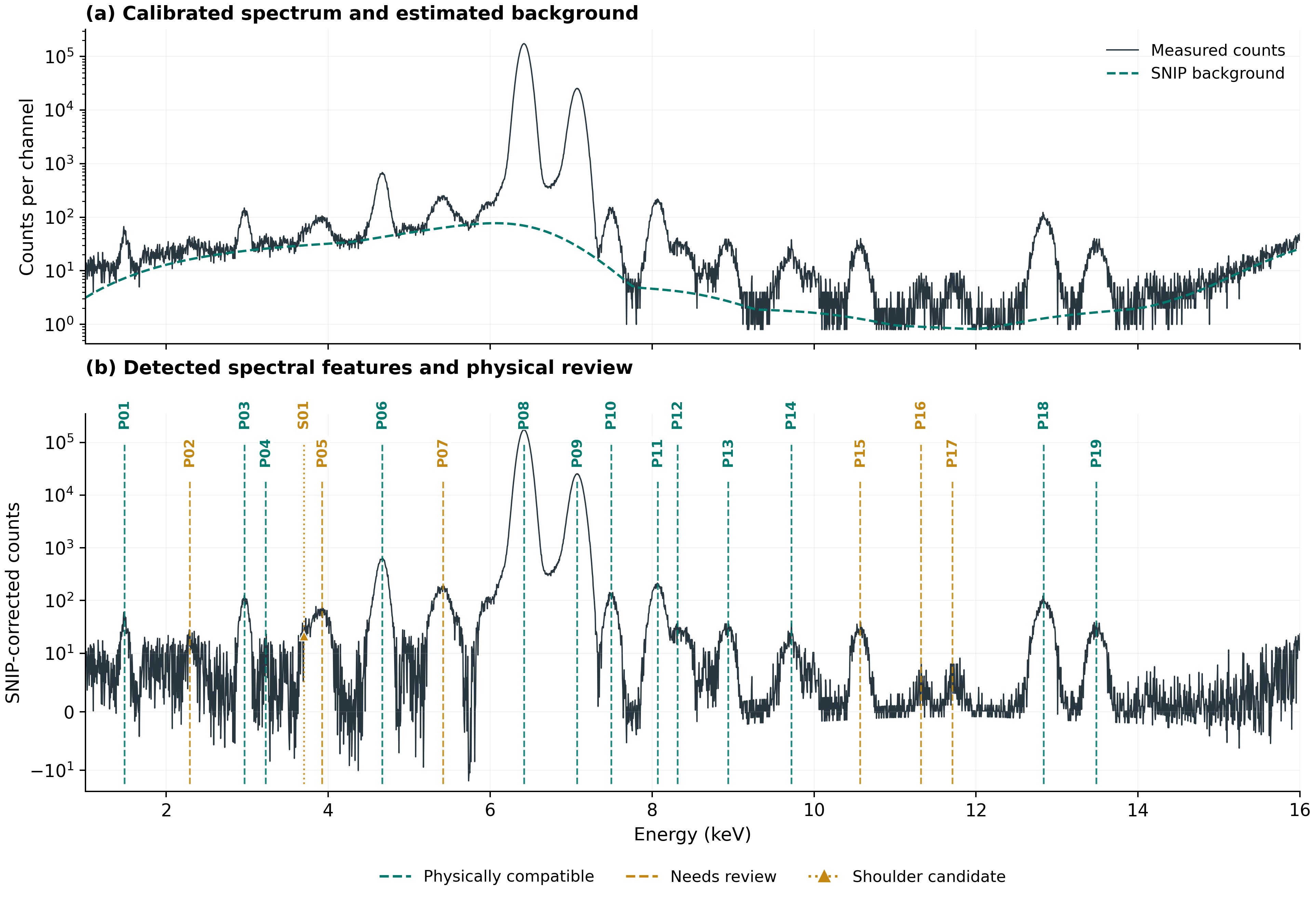}
    \caption{Complete identification workflow applied to SS452.
    (a) Calibrated spectrum and estimated SNIP background.
    (b) Background-corrected spectrum with detected peaks,
    shoulder candidates and physical verification results.}
    \label{fig:complete_workflow}
\end{figure}

The complete identification workflow was applied to the SS452 reference sample using the ViT classifier. The results are presented in Figure~\ref{fig:complete_workflow}.

Using a classification threshold of 0.90, the ViT proposed ten elements, eight of which were listed in the available reference composition.

The independent spectral analysis detected 19 peaks and one shoulder. Among these 20 spectral features, 13 were assigned physically compatible interpretations and seven required further review.

Physical verification supported the presence of Fe, Ni, Cu and W. In particular, the peak at 8.312~keV was interpreted as an overlap between Ni K$\beta$ and W L$\alpha$.

Three peaks were attributed to instrumental artefacts, including an Fe escape peak at 4.665~keV and two Fe pile-up peaks at 12.832 and 13.485~keV.

Some spectral features remained ambiguous despite high classification scores. The peak at 5.417~keV could not be uniquely attributed to Cr, while the peak at 10.566~keV remained compatible with several interpretations, including As and Pb.

This example illustrates how physical verification complements the classification results by identifying spectral artefacts, examining overlapping emission lines and highlighting uncertain assignments.

\subsection{Campaign evaluation}
\label{sec:campaign_evaluation}

Collective supervision was evaluated on 40 synthetic test campaigns containing a total of 200 spectra.

Three configurations were compared for each neural network, including the original classifier, local supervision and collective supervision.

For this evaluation, suggested corrections were applied automatically to measure their effect on classification performance. All metrics were calculated using the
detectability criterion described in Section~\ref{sec:synthetic_generation}.

\begin{table}[H]
    \centering
    \small
    \renewcommand{\arraystretch}{1.2}
    \caption{Classification performance on synthetic test
    campaigns using different supervision methods.
    All metrics use micro averaging.}
    \label{tab:campaign_synthetic}
    \begin{tabular}{llccc}
        \hline
        Model & Supervision & $F_1$ & Precision & Recall \\
        \hline
        CNN & None       & 0.888 & 0.975 & 0.815 \\
            & Local      & 0.900 & 0.938 & 0.865 \\
            & Collective & \textbf{0.925} & 0.958 & 0.895 \\
        \hline
        ViT & None       & 0.894 & 0.936 & 0.856 \\
            & Local      & 0.903 & 0.946 & 0.863 \\
            & Collective & \textbf{0.943} & 0.988 & 0.902 \\
        \hline
        CNN--ViT & None       & 0.903 & 0.966 & 0.848 \\
                 & Local      & 0.912 & 0.974 & 0.857 \\
                 & Collective & \textbf{0.925} & 0.972 & 0.883 \\
        \hline
    \end{tabular}
\end{table}

As shown in Table~\ref{tab:campaign_synthetic}, collective supervision improved the F1 score of all three classifiers compared with both individual classification and local supervision.

The largest improvement was obtained with the ViT. The F1 score increased from 0.894 to 0.943, precision from 0.936 to 0.988 and recall from 0.856 to 0.902.
The number of false positives decreased from 39 to 7, while missed elemental contributions decreased from 96 to 65.

Collective supervision was also evaluated on the seven experimental steel reference samples. Two separate campaigns were considered, SS431--SS435 and SS451--SS452, due to differences in their reference compositions.

\begin{table}[H]
    \centering
    \small
    \renewcommand{\arraystretch}{1.2}
    \caption{Elemental proposals on experimental reference
    samples before and after collective corrections.}
    \label{tab:campaign_experimental}
    \begin{tabular}{lcccc}
        \hline
        & \multicolumn{2}{c}{Listed proposals}
        & \multicolumn{2}{c}{Unlisted proposals} \\
        \cline{2-3} \cline{4-5}
        Model & Before & After & Before & After \\
        \hline
        CNN     & 33 & 45 & 23 & 35 \\
        ViT     & 50 & 56 & 22 & 35 \\
        CNN--ViT & 44 & 51 & 16 & 20 \\
        \hline
    \end{tabular}
\end{table}

Collective supervision increased the number of proposals matching the available reference compositions for all three models. However, the number of unlisted proposals also increased.

The synthetic experiments also showed that genuine rare elemental contributions could be incorrectly rejected when their presence differed from the rest of the campaign.

For these reasons, collective supervision is used to highlight potential identification errors and provide suggestions for user review. The original classification results remain unchanged.

\section{Discussion}
\label{sec:discussion}

\subsection{Comparison of neural network architectures}
The three neural networks achieved similar classification performance on synthetic spectra. Combining convolutional layers and self-attention provided no clear improvement over the ViT, although the hybrid architecture required approximately 44\% fewer trainable parameters than the CNN.

Greater differences were observed on experimental spectra. The ViT proposed more elements matching the reference compositions, while the hybrid model produced fewer unlisted proposals.

Repeated training runs under comparable conditions and additional experimental measurements would be required to determine whether one architecture consistently outperforms the others.

\subsection{Transfer from synthetic to experimental spectra}

Synthetic spectra allow a large number of elemental combinations to be generated without requiring extensive experimental measurements. However, the performance of the trained models depends on how accurately the generator reproduces experimental conditions.

Although the simulated spectra reproduce the main characteristics of the measured spectra, differences remain in the background, peak profiles and relative intensities. Matrix effects, self-absorption and secondary fluorescence are also simplified or omitted in the current generator.

These differences may explain some of the discrepancies observed on experimental spectra. Weak emission lines and overlapping peaks remain particularly difficult to identify. The physical verification provides additional information in these situations, although some interpretations remain ambiguous.

We have recently started using XRFAI to analyse experimental XRF spectra in our laboratory. The first observations are encouraging, although they remain qualitative. We continue to use the method on different samples to assess its reliability and identify its limitations. A more complete evaluation will be reported in future work.

\subsection{Benefits and limitations of collective supervision}

The campaign results show that information from comparable samples can improve elemental identification. On synthetic campaigns, collective supervision increased the detectable micro-$F_1$ score of the ViT from 0.894 to 0.943. Both false positives and false negatives were reduced.

The improvement over local supervision suggests that the recurrence of an element across several spectra provides useful information beyond the analysis of individual measurements.

However, collective supervision can also reinforce systematic errors or question the presence of elements found in only one sample. On experimental campaigns, the number of proposals matching the reference compositions increased, but additional unlisted elements were also proposed.

For this reason, collective supervision is currently used to provide suggestions for user review. The original predictions remain available.

\subsection{Alternative approaches investigated}
NeuroEvolution of Augmenting Topologies (NEAT) \cite{stanley2002} was investigated as an alternative to conventional neural network training. Encouraging results were obtained on a simplified problem involving five elements. However, performance decreased considerably when extending the approach to 87 elements. The number of connections and the computational cost of evolution remain important limitations.

Bayesian inference was also investigated to distinguish between competing interpretations of ambiguous peaks. The results were sensitive to the selected energy regions and the assumptions of the physical model. Its reliability was insufficient for automatic identification. Posterior predictive checks were also performed to assess the consistency of the proposed interpretations \cite{gelman1996}.

\subsection{Limitations and future work}
The main limitation of this study is the small number of experimental reference samples. Further evaluation should include a wider range of materials with known compositions, different acquisition times and different experimental conditions.

Improving the synthetic spectrum generator is another priority. A more accurate description of matrix effects, detector response and spectral artefacts could reduce the differences between synthetic and experimental spectra.

Further work could also explore NEAT using a smaller number of physically meaningful inputs. This approach could reduce the complexity of the evolutionary search and improve its suitability for experimental applications.

Finally, collective supervision could be extended to larger measurement campaigns. A supervisory agent could combine information from previous measurements, physical checks and user decisions to assist the interpretation of new spectra. Particular attention should be given to preserving unusual elemental compositions and avoiding the propagation of systematic errors.

\section{Conclusion}
This study presents a method for elemental identification in XRF spectra combining synthetic spectrum generation, neural networks and physics-based spectral analysis.

The CNN, ViT and hybrid CNN--ViT achieved similar classification performances on synthetic spectra, with micro-$F_1$ scores of 0.870, 0.877 and 0.876, respectively. All three architectures outperformed logistic regression.

The combination of neural network predictions with peak and shoulder detection provided additional information for the interpretation of experimental spectra. Physical verification helped identify characteristic emission lines and spectral artefacts, while ambiguous interpretations were retained for user review.

Collective supervision further improved classification performance on synthetic measurement campaigns. For the ViT, the detectable micro-$F_1$ score increased from 0.894 to 0.943, with improvements in both precision and recall.

The results demonstrate the potential of combining synthetic data, deep learning and physical knowledge for assisted elemental identification. Further experimental validation on a wider range of materials is needed to assess the reliability of the method under different measurement conditions.

\section*{Code availability}
The source code and trained models are available at:
\url{https://github.com/Thometoto/XRFAI}.

\clearpage

\section*{Use of generative AI}
OpenAI Codex and ChatGPT were used to assist with software development and English language editing.

\end{document}